\documentclass[aps,pra,a4paper,10pt,reprint,twoside,superscriptaddress,
onecolumn,nofootinbib,longbibliography,noeprint,floatfix]{revtex4-2}
\usepackage{amsmath,amssymb,amsthm}
\usepackage{braket}
\usepackage{graphicx}
\usepackage{tikz}
\usetikzlibrary{arrows.meta,positioning}
\usepackage[colorlinks=true,linkcolor=blue,citecolor=blue,urlcolor=blue]{hyperref}
\usepackage[capitalize,nameinlink]{cleveref}
\usepackage{orcidlink}
\usepackage[caption=false]{subfig}
\usepackage{booktabs,multirow}
\usepackage{needspace}

\newtheorem{theorem}{Theorem}
\newcommand{\Prep}{\mathrm{PREP}}
\newcommand{\Select}{\mathrm{SELECT}}
\newcommand{\QFT}{\mathrm{QFT}}
\newcommand{\Id}{\mathbb I}

\begin{document}
\title{Quantum algorithm for vibronic simulation of molecular aggregates}
\author{Fred Sun \orcidlink{0009-0007-6045-9242}}
\affiliation{Xanadu, Toronto, ON, M5G 2C8, Canada}
\author{Robert A. Lang \orcidlink{0000-0002-4345-3566}}
\affiliation{Xanadu, Toronto, ON, M5G 2C8, Canada}
\author{Alexandra Ramôa \orcidlink{0000-0001-5781-7394}}
\affiliation{Xanadu, Toronto, ON, M5G 2C8, Canada}
\author{Matthew Pocrnic \orcidlink{0000-0002-0308-9376}}
\affiliation{Xanadu, Toronto, ON, M5G 2C8, Canada}
\author{Danial Motlagh \orcidlink{0009-0003-7655-4341}}
\affiliation{Xanadu, Toronto, ON, M5G 2C8, Canada}
% \noaffiliation
% \date{\today}

\begin{abstract}
Coupled electronic and nuclear dynamics govern energy conversion and transport in molecular aggregates, but can become prohibitively expensive to simulate classically as system size increases. In this work, we develop a qubitization-based quantum algorithm for vibronic simulations of molecular aggregates with multiple electronic states and vibrational modes per molecule. The model includes coordinate-dependent on-site and nearest-neighbour electronic transitions, with extensions to nonlinear multimode couplings. The encoding retains all excitation manifolds supported by the local electronic basis, enabling simulations beyond the single- and few-excitation regimes. Our representative linear vibronic model contains $36$ monomers arranged on a $6 \times 6$ lattice, with four electronic states and two vibrational modes per site, for which we use PennyLane to estimate that our algorithm requires $3.9 \times 10^3$ Toffoli gates and $573$ qubits to  block-encode the corresponding Hamiltonian. We outline prospective applications to triplet-pair dynamics in singlet-fission-enhanced photovoltaics, exciton transport in photocatalysts for hydrogen production, and singlet quenching in organic light-emitting diodes. Our algorithm provides a framework for investigating how molecular structure, packing, and excitation density influence vibronic dynamics of extended systems, with the aim of guiding the discovery of materials that support efficient exciton transport and conversion.
\end{abstract}
\maketitle

\section{Introduction}

% We consider an aggregate exciton-vibronic system on a 2D lattice structure where each site has its own electronic states and vibrational modes. The Hamiltonian contains uncoupled vibrations,
% on-site electronic couplings, and couplings between nearest neighbours. Each
% interaction combines an electronic transition with a potential acting on the
% nuclear registers.

The quantum dynamics of photoexcited molecular aggregates underpin technologies
ranging from solar cells and organic light emitting diodes (OLEDs) to photon
upconversion in catalysis~\cite{giannini2022,zhu2022,harada2026}. In each case, useful
conversion depends on the motion of excitons through an assembly of interacting
molecules. Excitations must reach interfaces that separate charge, supply energy
to catalytic processes, or encounter one another to generate higher-energy
emission. Their migration competes with localization and decay, making energy
transport a central determinant of material performance.
Monomer and dimer models can describe photo-induced dynamics on a single molecule
and energy transfer across one molecular contact. Connecting those local
processes to device performance requires determining how far excitons can
travel through the aggregate within their lifetime. In an organic
solar cell, for example, a thicker film
can absorb more light, including in regions farther from the donor--acceptor
interface. How many excitons from those regions reach the interface before
decaying determines how much of the added absorption can contribute to
photocurrent~\cite{giannini2022}. Predicting how molecular structure and
packing control this competition would provide a basis for designing
assemblies that direct absorbed energy towards a desired function.
Such predictions must also account for molecular motion within the aggregate,
since nuclear displacements change local excitation energies
and intermolecular electronic couplings, while electronic transitions change
the potentials experienced by the nuclei. This mutual influence produces
coupled exciton--vibrational dynamics, requiring a description beyond the
Born--Oppenheimer approximation~\cite{tiwari2013,schroeder2019}. Resolving which motions
facilitate transport, and which impede it, requires a dynamical description
that follows both electronic excitations and the coupled nuclear degrees of
freedom~\cite{tiwari2013,thomas2026,giannini2022}.

\addvspace{\baselineskip}

State-of-the-art classical methods for exciton--vibronic dynamics in aggregate
systems include the multilayer multiconfiguration time-dependent Hartree (ML-MCTDH)
approach and related matrix-product-state and tree-tensor-network
methods that propagate compressed representations of the vibronic
wavefunction~\cite{fischer2021,baiardi2019,schroeder2019}.
Although such methods have been applied to large model systems,
their favorable scaling is intrinsically conditional on sufficiently limited
entanglement growth in the chosen representation. As correlations spread
among electronic states and vibrational modes, maintaining accuracy can
require exponentially increasing computational
resources~\cite{schroeder2019,dunnett2021}. Classical simulations of large
aggregate systems therefore commonly target the low-exciton-density regime using
single- or few-excitation manifolds, often together with simplified descriptions of intra- and inter-site interactions
to reduce the state space and keep entanglement growth
tractable~\cite{baiardi2019,kloss2019,kundu2022}.
Furthermore, one-dimensional chains are commonly employed for these
calculations, as higher-dimensional connectivity can steeply increase the
cost of accurately representing the evolving
correlations~\cite{baiardi2019,kloss2019}. The growth of entanglement limits
accessible model complexities and propagation times, motivating quantum
simulation in regimes where an accurate
classical representation becomes prohibitively costly.

\addvspace{\baselineskip}

% Reserve room for the opening of the final Introduction paragraph.
\Needspace{5\baselineskip}
In this work, we introduce an optimized qubitization-based approach to
time-evolution under exciton--vibronic Hamiltonians for molecular aggregates,
building on previous work for time-evolution under vibronic
Hamiltonians~\cite{motlagh2024}. We consider a general class of molecular
aggregate Hamiltonians on a two-dimensional lattice, with multiple electronic
states and vibrational modes at each site. The model includes
vibrational modulation of site energies, on-site electronic transitions, and
transitions involving neighbouring pairs of molecules. The encoding retains
all excitation manifolds supported by the local electronic basis, allowing
simulations at various excitation densities. These features provide a
framework for exploring coupled transport pathways beyond simple effective
models for exciton--vibronic dynamics. By following site populations,
vibrational excitations and their correlations, these
simulations could resolve the microscopic processes that govern energy
transport in technologically relevant molecular aggregates, and could be deployed to assess
how chemical substitution, molecular orientation and intermolecular separation alter transport pathways,
providing predictive guidance for materials that
promote useful excitation transfer. We begin by defining the aggregate Hamiltonian and providing a review of key algorithmic primitives in \cref{sec:model}, followed by a description of our quantum algorithm in \cref{sec:qubitization}. We then discuss a number of potential technologically relevant applications of our algorithm in \cref{sec:applications} accompanied by resource estimates on representative system sizes. In particular, we find that for an aggregate system consisting of $36$ monomers arranged on a $6 \times 6$ lattice, with four electronic states and two vibrational modes per site, our algorithm requires approximately $3.9 \times 10^3$ Toffoli gates to block encode the corresponding Hamiltonian using $573$ qubits.

\section{Preliminaries}
\label{sec:model}

Our construction extends the vibronic model of Ref.~\cite{motlagh2024} to an aggregate system of $N_s=N_xN_y$ interacting sites arranged on an $N_x\times N_y$ rectangular lattice with open boundaries. Each site $s=(s_x,s_y)$ contains $N_e$ electronic states and $M$ vibrational modes, with interactions between sites restricted to nearest neighbours. We number the sites row by row as $s=0,\ldots,N_s-1$, the electronic states of each site by $u=0,\ldots,N_e-1$, and the vibrational modes of each site by $r=0,\ldots,M-1$. The full space contains the electronic states and nuclear coordinates of every site.

\subsection{Aggregate Hamiltonian}\label{sec:hamiltonian}

The aggregate Hamiltonian contains contributions from a harmonic term, on-site couplings, and couplings between nearest neighbours:
\begin{align}
    H=H_{\text{harm}}+H_{\mathrm{OS}}+H_{\mathrm{NN}}.
    \label{eq:hamiltonian}
\end{align}
The harmonic term is defined as
\begin{align}
    H_{\text{harm}}
    =
    \sum_{s=0}^{N_s-1}\sum_{r=0}^{M-1}
    \frac{\omega_r}{2}
    \left(P_{s,r}^2+Q_{s,r}^2\right),
    \label{eq:harmonic}
\end{align}
where $Q_{s,r}$ and $P_{s,r}$ are the position and momentum operators acting on the $r$th vibrational mode of site $s$, with site-independent frequencies $\omega_r$.

\addvspace{\baselineskip}
% The harmonic term describes the uncoupled vibrations. Writing $Q_{s,r}$ and $P_{s,r}$ for the position and momentum operators, respectively, acting on mode $r$ at site $s$, we have
% \begin{align}
%     H_{\text{harm}}
%     =
%     \sum_{s=0}^{N_s-1}\sum_{r=0}^{M-1}
%     \frac{\omega_r}{2}
%     \left(P_{s,r}^2+Q_{s,r}^2\right).
%     \label{eq:harmonic}
% \end{align}
% We take $\omega_r$ to be the harmonic frequency associated with mode $r$, which is the same over all sites.\\

The on-site Hamiltonian describes the internal vibronic interaction between the nuclear and electronic degrees of freedom at every site
\begin{align}
    H_{\mathrm{OS}}
    =\sum_{s=0}^{N_s-1}
    \sum_{u,u'=0}^{N_e-1}
    V_{u'u}(\mathbf Q_s)\otimes\ket{u'}_s\bra{u}_s.
    \label{eq:onsite}
\end{align}
Here $V_{u'u}(\mathbf Q_s)$ couples the electronic states $u$ and $u'$ at site $s$, as a function of the nuclear coordinates $\mathbf Q_s=(Q_{s,0},\ldots,Q_{s,M-1})$ at site $s$.

\addvspace{\baselineskip}

% Keep the nearest-neighbour Hamiltonian with the definition of its terms.
\begin{samepage}
The nearest-neighbour Hamiltonian describes the vibronic interaction between neighbouring sites
\begin{align}
    H_{\mathrm{NN}}
    =\sum_{(s,t)\in\mathcal N}\,
    \sum_{\substack{u,u',v,v'=0\\u'\neq u,\;v'\neq v}}^{N_e-1}
    V_{u',v',u,v}(\mathbf Q_s,\mathbf Q_t)
    \otimes\ket{u',v'}_{s,t}\bra{u,v}_{s,t}.
    \label{eq:nearestneighbour}
\end{align}
Here $\mathcal N$ is the set of nearest-neighbour pairs on the rectangular lattice with open boundaries, and $V_{u',v',u,v}(\mathbf Q_s,\mathbf Q_t)$ couples the electronic state $u$ on site $s$ and $v$ on site $t$ to the electronic state $u'$ on site $s$ and $v'$ on site $t$ as a function of the collective nuclear coordinates of both sites.
\par
\end{samepage}

\addvspace{\baselineskip}

We expand each potential about a reference geometry, keeping terms up to degree $d$. For a fixed electronic transition, let $\mathbf Q=(Q_0,\ldots,Q_{L-1})$ collect the relevant mode coordinates for the sites where the electronic transition is happening: $\mathbf Q_s$ for an on-site term ($L=M$), or $(\mathbf Q_s,\mathbf Q_t)$ for a nearest-neighbour term ($L=2M$). Excluding the electronic labels, both potentials have the form
\begin{align}
    V(\mathbf Q)
    &=\sum_{|\alpha|\leq d}c_\alpha\mathbf Q^\alpha
    \nonumber\\
    &=c\mathbb I+\sum_{r=0}^{L-1}c_rQ_r
    +\sum_{0\leq r\leq r'<L}c_{rr'}Q_rQ_{r'}+\cdots.
\end{align}
Here $\mathbf Q^\alpha=\prod_{r=0}^{L-1}Q_r^{\alpha_r}$, where each $\alpha_r$ is a nonnegative integer and $|\alpha|=\sum_r\alpha_r$ is the degree of the term. For nearest neighbours, the products can involve either or both sites, including terms such as $Q_{s,r}Q_{t,r'}$. The scalar coefficients in the expansion are real and depend on the particular electronic transition, $(u',u)$ for onsite and $(u',v',u,v)$ for nearest neighbor, but are taken to be independent of the particular site or neighbouring pair.

\subsection{Linear Vibronic Coupling}\label{sec:lvc}

For the remainder of this work, we will first describe the implementation of the aggregate model within the Linear Vibronic Coupling (LVC) regime, meaning the nuclear potentials $V(\mathbf Q)$ are only expanded up to first degree ($d=1$)
\begin{align}
    H_{\mathrm{OS}}
    &=\sum_{s=0}^{N_s-1}\sum_{u,u'=0}^{N_e-1}
    \left(c^{(u',u)}\mathbb I+
    \sum_{r=0}^{M-1}c_r^{(u',u)}Q_{s,r}\right)
    \otimes\ket{u'}_s\bra{u}_s,\\
    H_{\mathrm{NN}}
    &=\sum_{\substack{0\leq s<t<N_s\\(s,t)\in\mathcal N}}
    \sum_{\substack{u,u',v,v'=0\\u'\neq u,\;v'\neq v}}^{N_e-1}
    \left(c^{(u',v',u,v)}\mathbb I+
    \sum_{r=0}^{M-1}c_r^{(u',v',u,v)}(Q_{s,r}+Q_{t,r})\right)
    \otimes\ket{u',v'}_{s,t}\bra{u,v}_{s,t}.
\end{align}
We discuss higher-degree implementations in \cref{subsec:degrees}.

\subsection{Qubit Representation}

Each mode is discretized into $K=2^k$ grid points using
$k=\log_2K$ qubits with grid spacing $\Delta=\sqrt{2\pi/K}$.
The position operator $Q_{s,r}$ acts on the nuclear
register $\ket{x_{s,r}}$ as
\begin{align}
    Q_{s,r}\ket{x_{s,r}}
    =
    \Delta x_{s,r}\ket{x_{s,r}},
\end{align}
where $x_{s,r}\in\{-2^{k-1},\ldots,2^{k-1}-1\}$
is a signed integer in two's complement. The operator
norm is $\|Q\|=\Delta\cdot2^{k-1}$. We use the same
grid at every site and mode. The corresponding momentum
operator is defined by
\begin{align}
    P_{s,r}=\QFT_{s,r}^{\dagger}Q_{s,r}\QFT_{s,r},
    \label{eq:momentum}
\end{align}
where $\QFT$ represents the Quantum Fourier Transform.
The QFT acts only on the selected mode register. Each site's electronic states are encoded in a $n_e=\lceil\log_2N_e\rceil$-qubit register. If $N_e$ is not a power of two, coefficients involving unused electronic states are set to zero. The total aggregate system is therefore encoded in $N_s(\lceil\log_2N_e\rceil+M\log_2K)$ qubits.

\subsection{Linear combination and product of block-encodings}\label{sec:lcu_and_products_of_BE}

Given an operator $A$, a block-encoding of $A$ is the unitary $U_A$ defined as
\begin{align}
    (\bra{0}_a\otimes\Id)U_A(\ket{0}_a\otimes\Id)
    =\frac{A}{\lambda_A}.
    \label{eq:blockdef}
\end{align}
Here $\lambda_A$ is the normalization factor and $\ket{0}_a$ is the all-zero state of the ancilla register used to project the unitary onto the desired subspace.

\addvspace{\baselineskip}

To build a linear combination of several block-encoded operators, let $U_j$ block encode $A_j/\lambda_j$, with
$\lambda_j>0$, and define the operations $\Prep$ and $\Select$ as
\begin{align}
    \Prep\ket{0}&=\sum_j\sqrt{\frac{\lambda_j}{\lambda}}\ket{j},
    \qquad \lambda=\sum_j\lambda_j,\\
    \Select&=\sum_j\ket{j}\bra{j}\otimes U_j.
\end{align}
The sequence of operation $\Prep^\dagger \cdot \Select \cdot \Prep$ then block encodes $\sum_jA_j/\lambda$.

\addvspace{\baselineskip}

One could also build products of several block-encoded operators through a sequential application of their associated block-encodings using disjoint ancillary registers. Define $U_A$ and $U_B$ as
\begin{align}
    (\bra{0}_a\otimes\Id)U_A(\ket{0}_a\otimes\Id)
    =\frac{A}{\lambda_A}, \qquad (\bra{0}_b\otimes\Id)U_B(\ket{0}_b\otimes\Id)
    =\frac{B}{\lambda_B},
\end{align}
where $a$ and $b$ are separate ancillary registers. $U_BU_A$ then block encodes their product
\begin{align}\label{eq:product_of_BE}
    (\bra{0}_a\bra{0}_b\otimes\Id)U_BU_A(\ket{0}_a\ket{0}_b\otimes\Id)
    =\frac{B\,A}{\lambda_B\cdot \lambda_A}.
\end{align}

\section{Quantum algorithm} \label{sec:qubitization}

We now describe our qubitization-based quantum algorithm for implementing the time-evolution operator, $e^{-iHt}$, under the Hamiltonian defined in \cref{sec:hamiltonian}. Qubitization-based algorithms for Hamiltonian simulation build a qubitized walk operator from a block-encoding of $H/\lambda$~\cite{low2019hamiltonian}, and use the technique of generalized quantum signal processing (GQSP)~\cite{low2017optimal, motlagh2024generalized} to implement an $\epsilon$-approximation of $e^{-iHt}$ using $\mathcal{O}(\lambda t + \log(1/\epsilon))$ calls to the walk operator~\cite{berry2024doubling,pocrnic2026improved}. Obtaining a block-encoding of the corresponding Hamiltonian therefore becomes the central task in constructing such algorithms. This section presents our algorithm for block encoding the aggregate Hamiltonian defined in \cref{sec:hamiltonian}. We block encode the harmonic and the interaction Hamiltonians separately and combine them via an outer LCU. We will focus on aggregate systems on 2D lattices, and in \cref{subsec:3d} we propose an extension to 3D lattices.

\subsection{Interaction Hamiltonian} \label{subsec:int}

We now describe our algorithm for block-encoding the non-harmonic part of the Hamiltonian
\begin{align}
    H_{\mathrm{INT}} = H_{\mathrm{NN}} + H_{\mathrm{OS}}.
\end{align}
We begin with the nearest-neighbour term and then describe how both Hamiltonians can be implemented together using the same circuit by only changing the amplitudes in $\Prep$.

\addvspace{\baselineskip}

Consider the nearest-neighbour Hamiltonian from \cref{eq:nearestneighbour}
\begin{align}
    H_{\mathrm{NN}}
    &=
    \sum_{(s,t)\in\mathcal N}\,\,
    \sum_{\substack{u,u',v,v'=0\\u'\neq u,\;v'\neq v}}^{N_e-1}
    V_{u',v',u,v}(\mathbf Q_s,\mathbf Q_t)
    \otimes\ket{u',v'}_{s,t}\bra{u,v}_{s,t}.
\end{align}
Here $s=(s_x,s_y)$ and $t=(t_x,t_y)$ are neighbouring sites on the 2D lattice. To formalize this, let us define a direction bit $\mu\in\{0,1\}$ to identify a neighbour in the positive $x$ direction when $\mu=0$, or the positive $y$ direction when $\mu=1$: 
\begin{align}
    t=(s_x+1-\mu,\;s_y+\mu).
\end{align}
% Keep the nearest-neighbour sum with the explanation of its bounds.
\begin{samepage}
We can then rewrite the nearest-neighbour Hamiltonian as
\begin{align}
    H_{\mathrm{NN}}
    &=
    \sum_{\mu=0}^{1}
    \sum_{s_x=0}^{N_x-2+\mu}
    \sum_{s_y=0}^{N_y-1-\mu}
    \sum_{\substack{u,u',v,v'=0\\u'\neq u,\;v'\neq v}}^{N_e-1}
    V_{u',v',u,v}(\mathbf Q_s,\mathbf Q_t)
    \otimes\ket{u',v'}_{s,t}\bra{u,v}_{s,t}.
\end{align}
The coordinate bounds exclude neighbours outside the lattice, and each neighbouring pair is counted once.
\par
\end{samepage}
\addvspace{\baselineskip}

Let us focus on the linear regime (\cref{sec:lvc}) where the potential takes the form
\begin{align}
    V_{u',v',u,v}(\mathbf Q_s,\mathbf Q_t)
    =
    c^{(u',v',u,v)}\mathbb I
    +\sum_{r=0}^{M-1}
    c_r^{(u',v',u,v)}(Q_{s,r}+Q_{t,r}),
\end{align}
and define $p\in\{0,1\}$ to identify the site the position operator acts on
\begin{align}\label{eq:sp}
    s_p=(s_x+\neg\mu\land p,\;s_y+\mu \land p),
\end{align}
where $\neg$ is the logical NOT and $\land$ is the logical AND. Thus, $s_0=s$ and $s_1=t$. Using $p$, we rewrite the potential as
\begin{align}\label{eq:nuc_pot_p}
    V_{u',v',u,v}(\mathbf Q_s,\mathbf Q_t)
    =
    \sum_{p=0}^{1}\sum_{r=0}^{M}
    c_r^{(u',v',u,v)}Q_{s_p,r}.
\end{align}
For $r=M$, we define $Q_{s_p,M}=\mathbb I$ and $c_M^{(u',v',u,v)}=c^{(u',v',u,v)}/2$, so the two endpoint branches together give the constant term once.

\addvspace{\baselineskip}

\begin{figure*}[t]
    \centering
    \includegraphics[width=0.7\linewidth]{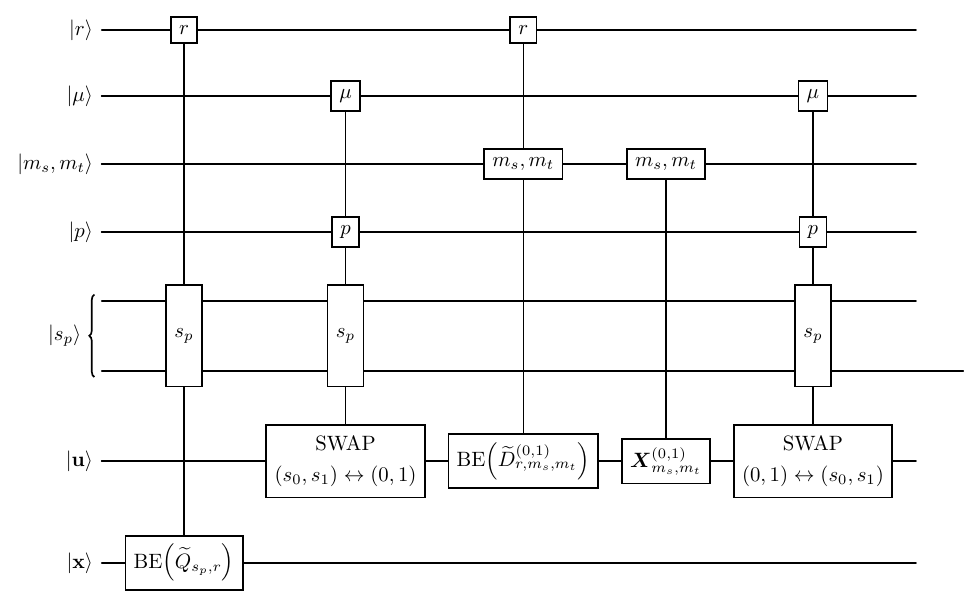}
    \caption{SELECT circuit for the block-encoding of $H_{\mathrm{INT}}$, where $\widetilde Q=Q/\|Q\|$ and $\widetilde D=D/\|D\|$. Using the endpoint address, we first apply the multiplexed position block-encoding procedure from \cref{app:multiplexed_q}. We then swap the corresponding electronic registers into the top two electronic registers, block encode the diagonal coefficient operators using the procedure in \cref{app:coeff}, apply the corresponding XOR shifts, and swap the electronic registers back.}    \label{fig:be_interaction}
\end{figure*}

For each mode label $r$, we collect the coefficients and their associated electronic transitions into the operator
\begin{align}
    C_r
    =
    \sum_{\substack{u,u',v,v'=0\\u'\neq u,\;v'\neq v}}^{N_e-1}
    c_r^{(u',v',u,v)}
    \ket{u',v'}\bra{u,v}.
\end{align}
Writing $C_r^{(s,t)}$ for this operator acting on the electronic registers at sites $s$, and $t$, the Hamiltonian becomes
\begin{align}\label{eq:simplified_hnn}
    H_{\mathrm{NN}}
    =
    \sum_{\mu=0}^{1}
    \sum_{s_x=0}^{N_x-2+\mu}
    \sum_{s_y=0}^{N_y-1-\mu}
    \sum_{p=0}^{1}\sum_{r=0}^{M}
    Q_{s_p,r}\otimes C_r^{(s,t)}.
\end{align}
Next, we further decompose $C_r^{(s,t)}$ based on the XOR fragmentation introduced in Ref.~\cite{motlagh2024}
\begin{align}
    C_r^{(s,t)} &= \sum_{m_s, m_t \neq 0}^{N_e -1}\,\, \sum_{u, v =0}^{N_e -1} c_r^{(u\oplus m_s,v \oplus m_t,u,v)}
    \ket{u\oplus m_s,v \oplus m_t}\bra{u,v}_{s,t},\\
    &=\sum_{m_s, m_t \neq 0}^{N_e -1} \boldsymbol{X}^{(s,t)}_{m_s, m_t} \, D^{(s,t)}_{r,m_s, m_t}.
\end{align}
Here $u\oplus m_s$ corresponds to the bit-wise XOR product between the bitstring representations of $u$ and $m_s$, $\boldsymbol{X}^{(s,t)}_{m_s, m_t}$ is the series of NOT gates implementing $\sum_{u,v} \ket{u\oplus m_s,v \oplus m_t}\bra{u,v}_{s,t}$, and $D^{(s,t)}_{m_s, m_t}$ is the diagonal operator
\begin{equation}
    D^{(s,t)}_{r,m_s, m_t} = \sum_{u,v = 0}^{N_e -1} c_r^{(u\oplus m_s,v \oplus m_t,u,v)}
    \ket{u,v}\bra{u,v}_{s,t}\,.
\end{equation}
Subbing this back into \cref{eq:simplified_hnn}, we get
\begin{align}\label{eq:factored_hnn}
    H_{\mathrm{NN}}
    =
    \sum_{\mu=0}^{1}
    \sum_{s_x=0}^{N_x-2+\mu}
    \sum_{s_y=0}^{N_y-1-\mu}
    \sum_{p=0}^{1}\sum_{r=0}^{M}
    \sum_{m_s, m_t \neq 0}^{N_e -1}
    Q_{s_p,r}\otimes \boldsymbol{X}^{(s,t)}_{m_s, m_t}  \, D^{(s,t)}_{r,m_s, m_t}.
\end{align}

From here, our strategy is to block encode $H_{\mathrm{NN}}$ as a linear combination of block-encodings of each term \mbox{$Q_{s_p,r}\otimes\boldsymbol{X}_{m_s,m_t}^{(s,t)}D_{r,m_s,m_t}^{(s,t)}$}. Each term is subsequently block-encoded as a product of the block-encodings of $Q_{s_p,r}$ and $\boldsymbol{X}_{m_s,m_t}^{(s,t)}D_{r,m_s,m_t}^{(s,t)}$ (\cref{sec:lcu_and_products_of_BE}). Our procedure for the block-encoding of each term in the product is described in \cref{app:primitives}.

\addvspace{\baselineskip}

The on-site Hamiltonian has the same form, but the position and electronic operators act only at one site:
\begin{align}
    H_{\mathrm{OS}} =\sum_{s_x=0}^{N_x-1}
    \sum_{s_y=0}^{N_y-1}\sum_{r=0}^{M}\sum_{m_s=0}^{N_e-1}Q_{s,r}\otimes\boldsymbol{X}_{m_s}^{(s)} D_{r,m_s}^{(s)},
\end{align}
where
\begin{align}
    D_{r,m_s}^{(s)}
    =
    \sum_{u=0}^{N_e-1}
    c_r^{(u\oplus m_s,u)}
    \ket{u}_s\bra{u}_s.
\end{align}
$\boldsymbol{X}_{m_s}^{(s)}$ applies the XOR shift $m_s$ to the electronic register at site $s$, with $\boldsymbol{X}_0^{(s)}=\mathbb I$. For $r=M$, we use the full on-site constant coefficient, without the factor of $1/2$ used for nearest-neighbour terms. We include these terms in the same circuit by setting $m_t=0$ and keeping $\mu=p=0$. We next describe how PREP combines both types of terms, followed by the shared SELECT circuit.

\subsubsection{PREP for the Interaction Hamiltonian}

\begin{figure*}[t]
    \centering
    \includegraphics[width=0.8\linewidth]{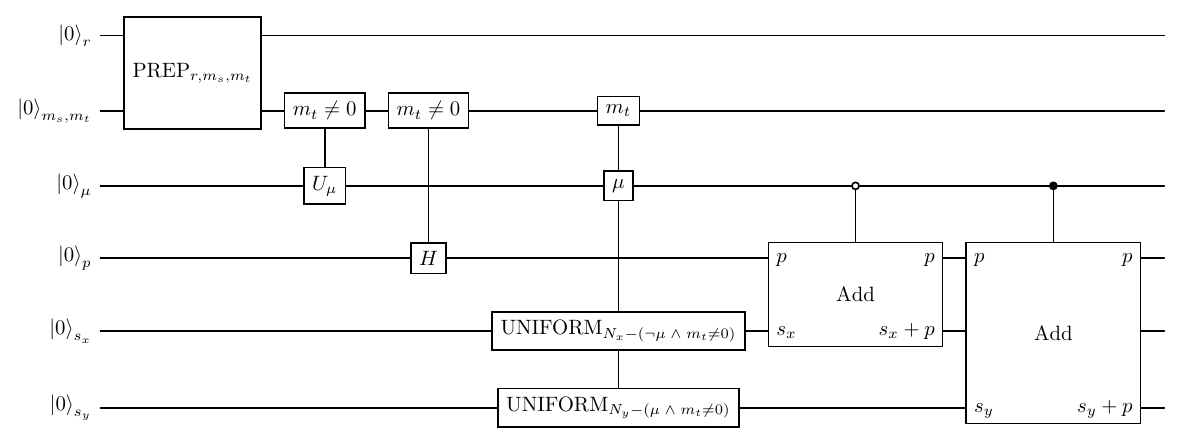}
    \caption{PREP circuit for the block-encoding of $H_{\mathrm{INT}}$. We first prepare a weighted superposition over modes and electronic shifts. For nearest-neighbour terms, we prepare $\mu$ with weights proportional to the number of pairs along each direction and $p$ in $\ket{+}$. The site index registers are prepared uniformly over $s_x=0,\ldots,N_x-2+\mu$ and $s_y=0,\ldots,N_y-1-\mu$, so they label the initial site of each valid neighbouring pair. For on-site terms, we keep $\mu=p=0$ and prepare these registers uniformly over $s_x=0,\ldots,N_x-1$ and $s_y=0,\ldots,N_y-1$. The controlled adds prepare $s_p$ in the site registers.}
    \label{fig:prep_int}
\end{figure*}

PREP uses $m_t$ to distinguish the on-site and nearest-neighbour terms, and proceeds as follows.

\begin{enumerate}
    \item \textbf{Modes and electronic shifts.} We prepare a weighted superposition over $r=0,\ldots,M$, with $m_s=0,\ldots,N_e-1$ for on-site terms ($m_t=0$), and $m_s,m_t=1,\ldots,N_e-1$ for nearest-neighbour terms. The weights are
    \begin{align}
        w_{r,m_s,m_t}
        =
        \begin{cases}
            N_s\,\|Q_{s,r}\|\cdot\|D_{r,m_s}^{(s)}\|, & m_t=0,\\
            2N_{\mathrm{NN}}\, \|Q_{s,r}\|\cdot \|D_{r,m_s,m_t}^{(s,t)}\|, & m_t\neq0.
        \end{cases}
    \end{align}
    Here $N_{\mathrm{NN}}=(N_x-1)N_y+N_x(N_y-1)$ is the number of neighbouring pairs, and $\|Q_{s,M}\|=1$. Each prepared amplitude is $\sqrt{w_{r,m_s,m_t}/\lambda_{\mathrm{INT}}}$, where 
    \begin{align}
    \lambda_{\mathrm{INT}}=\sum_{r=0}^{M}\left(\sum_{m_s=0}^{N_e-1}w_{r,m_s,0}+\sum_{m_s,m_t=1}^{N_e-1}w_{r,m_s,m_t}
    \right).
\end{align}
    
    \item \textbf{Direction and endpoint.} We initialize $\mu,p$ in $\ket{0}$. Controlled on $m_t\neq0$, we prepare
    \begin{align}
            \ket{0}_\mu
            \longmapsto
            \sqrt{\frac{(N_x-1)N_y}{N_{\mathrm{NN}}}}\ket{0}_\mu
            +
            \sqrt{\frac{N_x(N_y-1)}{N_{\mathrm{NN}}}}\ket{1}_\mu,
        \end{align}
    and apply a Hadamard to $p$. The direction weights account for the number of neighbouring pairs along each axis. For on-site terms ($m_t = 0$), both $\ket{\mu}$ and $\ket{p}$ remain as $\ket{0}$.

    \item \textbf{Uniform coordinate preparation.} We prepare a uniform superposition over 2 coordinate registers
    \begin{align}
        \ket{0}_{s_x}\ket{0}_{s_y}
        \longmapsto
        \frac{1}{\sqrt{L_xL_y}}
        \sum_{s_x=0}^{L_x-1}
        \sum_{s_y=0}^{L_y-1}
        \ket{s_x,s_y},
    \end{align}
    using the procedure from Ref.~\cite{Babbush_2018}, where $L_x$ and $L_y$ are controlled on the registers containing $m_t$ and $\mu$
    \begin{align} \label{eq:dimensions}
    (L_x,L_y)
    =
    \begin{cases}
        (N_x,N_y), & m_t=0,\\
        (N_x-1,N_y), & m_t\neq0,\;\mu=0,\\
        (N_x,N_y-1), & m_t\neq0,\;\mu=1.
    \end{cases}
\end{align}
    \item \textbf{Endpoint address.} Controlled on $\mu =0$, we add $p$ to the $s_x$ register, and controlled on $\mu=1$, we add $p$ to the $s_y$ register:
    \begin{align}
       \ket{s_x}\ket{s_y} \longmapsto \ket{s_x+\neg\mu\land p}\ket{s_y + \mu \land p},
    \end{align}
    which is equivalent to $\ket{s_p}$ from \cref{eq:sp}.
    
    %\fred{from here can be removed} swap the coordinate registers and add $p$ to the first register
    %\begin{align}
     %   \ket{\mu}\ket{p}\ket{s_x, s_y}\longmapsto \ket{\mu}\ket{p}\ket{j, h},
    %\end{align}
    %where $j=(1-\mu)s_x+\mu s_y+p$ and $h=\mu s_x+(1-\mu)s_y$. We call $s_p=(j,h)$ the endpoint address. Together with $\mu$ and $p$, they identify the corresponding neighboring pair to be implemented and which of the two neighboring site's $r$th we act on.

    % \item \textbf{Endpoint address.} Controlled on $\mu$, we swap the coordinate registers so that the coordinate along the direction $\mu$ is in the first register, labelled $j$, and the other coordinate is labelled $h$. We then add $p$:
    % \begin{align}
    %     \ket{j}\ket{p}\longmapsto\ket{j+p}\ket{p}.
    % \end{align}
    % We call $(j+p,h)$ the endpoint address. Together with $\mu$, it identifies the site $s_p$ where the position operator acts. The endpoint address, $\mu$, and $p$ also determine the selected neighbouring pair. Indeed, subtracting $p$ recovers the initial coordinate $j$, and $\mu$ gives the direction to its neighbour. For on-site terms, $\mu=p=0$, so these operations leave the coordinates unchanged.
\end{enumerate}

The full procedure gives
\begin{align}
    \Prep_{\mathrm{INT}}\ket{0}
    &=
    \sum_{r=0}^{M}\sum_{m_s=0}^{N_e-1}
    \sqrt{\frac{w_{r,m_s,0}}{\lambda_{\mathrm{INT}}N_s}}
    \sum_{s_x=0}^{N_x-1}
    \sum_{s_y=0}^{N_y-1}
    \ket{r,m_s,0,0,0}\ket{s_p}
    \nonumber\\
    &\quad+
    \sum_{r=0}^{M}\sum_{m_s,m_t=1}^{N_e-1}
    \sqrt{\frac{w_{r,m_s,m_t}}
    {2\lambda_{\mathrm{INT}}N_{\mathrm{NN}}}}
    \sum_{\mu=0}^{1}
    \sum_{s_x=0}^{N_x-2+\mu}
    \sum_{s_y=0}^{N_y-1-\mu}
    \sum_{p=0}^{1}
    \ket{r,m_s,m_t,\mu,p}\ket{s_p}.
\end{align}
The circuit implementation for $\Prep_{\mathrm{INT}}$ is shown in Fig.~\ref{fig:prep_int}.

\subsubsection{SELECT for the Interaction Hamiltonian}
The SELECT procedure for $H_{\mathrm{INT}} = H_{\mathrm{OS}}+H_{\mathrm{NN}}$ proceeds as follows. 

\begin{enumerate}
    \item \textbf{Position block-encoding.} We use the prepared endpoint $s_p$ and mode index $r$ to apply the multiplexed position block-encoding from \cref{app:multiplexed_q} to block encode $Q_{s_p,r}/\|Q\|$ for $r<M$. For $r=M$, we apply the identity.

    \item \textbf{Swap in the corresponding electronic registers.} We use the endpoint $s_p= (s_0,s_1)$, along with $\mu$ and $p$, to identify the site or neighbouring pair associated with the selected term. We swap the electronic registers corresponding to $s_0$ and $s_1$ into the top 2 electronic registers. For on-site terms, $p=0$, so the electronic register of the corresponding site is placed in the top register. 
    
    \item \textbf{Diagonal block-encoding.} Controlled on the registers $\ket{r,m_s,m_t}$, we block encode $D_{r,m_s,m_t}^{(0,1)}/\|D_{r,m_s,m_t}^{(0,1)}\|$ using the procedure described in \cref{app:coeff}.    
    
    \item \textbf{Electronic shifts.} Controlled on the registers $\ket{m_s,m_t}$, we apply $\boldsymbol{X}^{(0,1)}_{m_s, m_t}$ to the top 2 electronic registers. This implements $\boldsymbol{X}_{m_s,m_t}^{(0,1)}$, mapping $\ket{u,v}_{0,1}$ to $\ket{u\oplus m_s,v\oplus m_t}_{0,1}$. For on-site terms, $m_t=0$, so there is no shift on $\ket{v}_1$.

    \item \textbf{Swap back.} We swap the electronic registers back to their original sites.
\end{enumerate}

Writing $\widetilde{Q}_{s,r}$ and $\widetilde{D}_{r,m_s}^{(s)}$ for the block-encodings of the corresponding normalized operators, SELECT acts on the prepared labels as
\begin{align}
    \Select_{\mathrm{INT}}
    &=
    \sum_{r=0}^{M}\sum_{m_s=0}^{N_e-1}
    \sum_{s_x=0}^{N_x-1}\sum_{s_y=0}^{N_y-1}
    \ket{r,m_s,0,0,0,s_p}
    \bra{r,m_s,0,0,0,s_p}
    \nonumber\\
    &\qquad\otimes
    \left(
        \widetilde{Q}_{s,r}\otimes
        \boldsymbol{X}_{m_s}^{(s)}
        \widetilde{D}_{r,m_s}^{(s)}
    \right)
    \nonumber\\
    &\quad+
    \sum_{r=0}^{M}\sum_{m_s,m_t=1}^{N_e-1}
    \sum_{\mu=0}^{1}
    \sum_{s_x=0}^{N_x-2+\mu}
    \sum_{s_y=0}^{N_y-1-\mu}
    \sum_{p=0}^{1}
    \ket{r,m_s,m_t,\mu,p,s_p}
    \bra{r,m_s,m_t,\mu,p,s_p}
    \nonumber\\
    &\qquad\otimes
    \left(
        \widetilde{Q}_{s_p,r}\otimes
        \boldsymbol{X}_{m_s,m_t}^{(s,t)}
        \widetilde{D}_{r,m_s,m_t}^{(s,t)}
    \right).
\end{align}
For $r=M$, the position block-encoding is the identity. Applying $\Prep_{\mathrm{INT}}^\dagger$ combines these terms with the prepared weights, giving a block-encoding of $H_{\mathrm{INT}}/\lambda_{\mathrm{INT}}$.

\subsection{Harmonic Hamiltonian}
\label{sec:harmonic}

\begin{figure*}[t]
    \centering
    \includegraphics[width=0.7\linewidth]{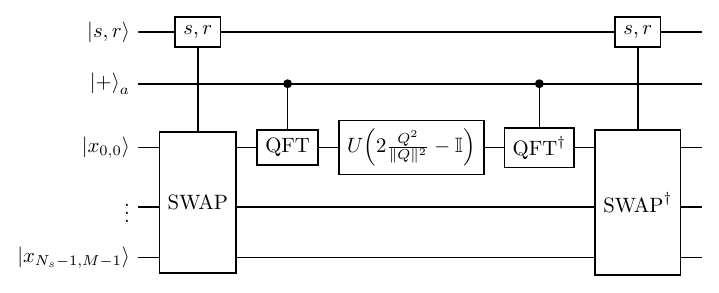}
\caption{The $\Select$ circuit for block-encoding the harmonic Hamiltonian. We begin by swapping the mode register corresponding to $(s,r)$ with that of $(0,0)$, and applying the quantum Fourier transform (QFT) to that register controlled on the ancilla $\ket{+}_a$. Next, we apply a block-encoding of the normalized second-order Chebyshev polynomial of $Q$, followed by another controlled-QFT and reversing the swap-network.}
\label{fig:be_vib}
\end{figure*}

We block encode the harmonic Hamiltonian 
\begin{align}
    H_{\text{harm}}
    =
    \sum_{s=0}^{N_s-1}\sum_{r=0}^{M-1}
    \frac{\omega_r}{2}
    \left(P_{s,r}^2+Q_{s,r}^2\right),
\end{align}
by first preparing a superposition over site and mode indices
\begin{align}
    \Prep_{\text{harm}}\ket{0}
    \propto
    \displaystyle\sum_{s=0}^{N_s-1}\sum_{r=0}^{M-1}
    \sqrt{\omega_r} \ket{+}_a\ket{s,r}.
\end{align}
% Keep the Chebyshev identity with its derivation and interpretation.
\begin{samepage}
Then using the indices $\ket{s,r}$, we swap the mode register $\ket{x_{s,r}}$ with $\ket{x_{0,0}}$, followed by a quantum Fourier transform (QFT) on that register controlled on the ancilla qubit $\ket{+}_a$ to select between the position and momentum branch. We then use the squaring subroutine of~\cite{pocrnic2026efficient} to block encode the square of the position operator using the second-order Chebyshev polynomial $T_2(x)=2x^2-1$, by applying the qubitized walk operator associated with the block-encoding of $Q_{0,0}$ twice
\begin{align}
    T_2\!\left(\frac{Q_{0,0}}{\|Q\|}\right)
    =2\frac{Q_{0,0}^2}{\|Q\|^2}-\mathbb I.
\end{align}
Since $\mathbb I$ only results in a global shift in the time-evolution operator, this trick saves a factor of 2 in the one-norm of the block-encoded harmonic term.
\par
\end{samepage}
\addvspace{\baselineskip}

Applying a controlled $\text{QFT}^\dagger$, reversing the swap, and applying $\Prep_\text{harm}^\dagger$, gives a block-encoding of
\begin{align}
    \frac{{H}_{\text{harm}}
    -\lambda_{\text{harm}}{\mathbb I}}
    {\lambda_{\text{harm}}},
\end{align}
where
\begin{align}
    \lambda_{\text{harm}}
    =\frac{N_s\|Q\|^2}{2}
    \sum_{r=0}^{M-1}\omega_r.
\end{align}
Figure~\ref{fig:be_vib} shows the circuit construction of the associated $\Select$ operator.

\subsection{Top-Level LCU}

The harmonic and interaction circuits share the same index
registers and use one combined PREP, with an additional qubit
$\ket{\text{top}}$ selecting the harmonic component when
$\text{top}=0$ and the interaction component when $\text{top}=1$.
We prepare this qubit as
\begin{align}
    \sqrt{\frac{\lambda_{\text{harm}}}{\lambda_{\text{total}}}}
    \ket{0}_{\text{top}}
    +
    \sqrt{\frac{\lambda_{\text{INT}}}{\lambda_{\text{total}}}}
    \ket{1}_{\text{top}},
    \qquad
    \lambda_{\text{total}}
    =\lambda_{\text{harm}}+\lambda_{\text{INT}},
\end{align}
in $\Prep$. $\Select$ then applies the harmonic
circuit when $\text{top}=0$ and the interaction circuit when
$\text{top}=1$. Applying PREP$^\dagger$ combines the two branches
through an LCU. The resulting circuit block encodes
\begin{align}
    \frac{H-\lambda_{\text{harm}}\mathbb I}
    {\lambda_{\mathrm{total}}}.
\end{align}
The constant shift changes the time-evolution only by a global phase.

\section{Applications} \label{sec:applications}

\begin{table*}[t]
    \centering
    \small
    \renewcommand{\arraystretch}{1.2}
    \setlength{\tabcolsep}{10pt}
    \begin{tabular}{@{}cccrrr@{}}
        \toprule
        Lattice
        & \shortstack{Modes\\per site}
        & \shortstack{Electronic states\\per site}
        & Toffolis
        & Ancillas
        & \shortstack{Total\\qubits} \\
        \midrule
        \multirow{2}{*}{$4\times4$}
        & \multirow{2}{*}{4}
        & 2 & 2,235 & 136 & 472 \\
        & & 4 & 3,411 & 142 & 494 \\
        \addlinespace[6pt]
        \multirow{2}{*}{$6\times6$}
        & \multirow{2}{*}{2}
        & 2 & 2,771 & 135 & 531 \\
        & & 4 & 3,949 & 141 & 573 \\
        \addlinespace[6pt]
        \multirow{2}{*}{$8\times8$}
        & \multirow{2}{*}{1}
        & 2 & 3,272 & 134 & 518 \\
        & & 4 & 4,761 & 140 & 588 \\
        \bottomrule
    \end{tabular}
    \caption{Estimated Toffoli and qubit counts for block encoding the aggregate Hamiltonian at different system sizes under a dense linear coupling regime, and using five qubits to discretize each vibrational mode.}
    \label{tab:aggregate_resources}
\end{table*}

Having described the quantum algorithm in the previous section, here we provide high-level outlines for three promising technologically-relevant applications of our algorithm. Namely, we describe its potential applications in singlet-fission-enhanced photovoltaics, organic photocatalysts, and organic light-emitting diodes (OLEDs). We also use PennyLane to provide resource estimates of our algorithm for block encoding the aggregate Hamiltonian at different system sizes within the linear coupling regime in \Cref{tab:aggregate_resources} \cite{pennylane2022}. The system sizes considered consist of open $4\times4$, $6\times6$,
and $8\times8$ monomer lattices. For exciton transport in
organic photocatalysts~\cite{zhu2022}, the three lattices place a central
excitation one, two, and three spacings from the nearest edge,
respectively, giving progressively more room to track the transient
spreading over several molecules that can assist migration~\cite{giannini2022}.
In singlet fission, correlated triplets can occupy sites a few molecular
spacings apart~\cite{wang2015}. The $6\times6$ and $8\times8$ lattices
accommodate separations of up to three and five spacings along a lattice
axis, respectively, with both triplets on interior sites. For quenching
by nearby triplets in OLEDs~\cite{liu2025}, the $4\times4$ lattice would allow for
the comparison of survival of an interior singlet with zero to four of its
nearest neighbours initially occupied by triplets. We elaborate on the application overviews below.

\subsection{Triplet-pair dynamics for singlet-fission-enhanced photovoltaics}
\label{subsec:app_singlet_fission}

Singlet fission provides the means for photovoltaics to go beyond the Shockley-Queisser limit in traditional solar technologies by producing two triplet excitations per absorbed photon from one initial singlet excitation~\cite{nagaya2025}. However, harvesting those triplets
depends on whether the initially correlated triplets can efficiently separate and migrate to the harvesting interface instead of recombining back to a singlet exciton~\cite{stern2017}. A local electronic basis for this
application would be $\mathcal E_s^{\mathrm{SF}}
  =\left\{
    |S_{0,s}\rangle,\ |S_{1,s}\rangle,\
    |T_{+,s}\rangle,\ |T_{0,s}\rangle,\ |T_{-,s}\rangle
    \right\}$, containing the ground and excited singlets and the three spin projections
of the lowest triplet. A triplet pair occupies two molecules in this
product space.

\addvspace{\baselineskip}

A calculation could start from a neighboring, singlet-coupled triplet
pair, with every other molecule electronically unexcited and all modes
in the ground states of their local electronic reference potentials.
Alternatively, following a photoexcited singlet through fission retains
the vibrational excitation generated during pair formation. Quantum simulations could help select
molecular derivatives and packing motifs that efficiently produce
separated triplets. Electronic-structure calculations would map changes
in substitution, intermolecular separation and relative molecular
displacement onto singlet--pair couplings, triplet hopping, pair binding
and vibrational potentials. Propagating these candidate Hamiltonians
would reveal whether a structural change that accelerates pair formation
also increases trapping or return to the singlet sector. Candidates
could then be compared by their time-dependent populations of separated
triplets under matched excitation conditions. For example, a packing
motif with slightly slower fission could be preferable if it allows
more pairs to escape before recombination. Identifying the nuclear
distortions responsible for trapping or escape would also suggest
which molecular motions to restrict or preserve through chemical
modification. The discovery target would be to identify systems that strike favorable balance of pair
formation, separation and survival across an extended aggregate.

\subsection{Exciton transport in organic photocatalysts for solar hydrogen production}
\label{subsec:app_hydrogen}

Efficient excitation transport through an organic absorber can improve
photocatalytic hydrogen production. Experiments connect extended exciton
diffusion with improved photocatalytic performance~\cite{zhu2022}, while
simulations link transport to transient delocalization driven by molecular
motion~\cite{giannini2022}. This application targets the transport step
within a uniform molecular aggregate.
A local electronic basis for this application would be $  \mathcal E_s^{\mathrm{H_2}}
  =\left\{|S_{0,s}\rangle,\ |S_{1,s}\rangle\right\}
  \label{eq:basis_hydrogen}$, where the ground singlet represents an unexcited molecule and the excited
singlet carries the migrating excitation.

\addvspace{\baselineskip}

A controlled calculation would excite one molecule in the aggregate,
leaving all other molecules in their electronic ground states.
Every vibrational mode would initially occupy its ground state on the
unexcited reference potential, representing a sudden optical excitation.
For materials discovery, the simulations could identify chromophores
and packing motifs that sustain excitation motion despite nuclear
relaxation. A central design variable is the balance between
intermolecular electronic coupling and the structural relaxation that
accompanies excitation~\cite{giannini2022}. Candidate derivatives could
have similar electronic couplings but different vibrational responses;
their quantum dynamics would test which supports greater spreading
under matched preparations. Mode-resolved comparisons could, for
example, establish whether rigidifying a molecular core suppresses
localization or removes motions that assist transfer. Combining
these results with candidate packing geometries would guide the search
for structures that retain effective transfer pathways as the nuclei
move. Spreading distances at fixed times would provide a transport
criterion for prioritizing synthesis, while independently supplied
excitation lifetimes would set the relevant observation window.

\subsection{Singlet quenching in OLEDs at high excitation density}
\label{subsec:app_oled}

Electrical electron--hole recombination in an organic light-emitting
diode (OLED) creates both singlets and triplets~\cite{diesing2024}.
Triplets remaining from earlier events can quench newly formed emissive
singlets, contributing to efficiency loss at high excitation density.
Suppressing this process has enabled high-radiance near-infrared
OLEDs~\cite{liu2025}. To describe the quenching dynamics, a local electronic basis could be taken to be 
$\mathcal E_s^{\mathrm{OLED}}
  =\left\{|S_{0,s}\rangle,\ |S_{1,s}\rangle\right\}
    \cup
    \left\{|T_{n,m,s}\rangle:
      n\in\mathcal N_T,\ m=-1,0,+1\right\},$  
with a ground singlet, an emissive singlet and three spin projections
for each retained triplet level. The set \(\mathcal N_T\) includes the
lowest triplet and higher triplets that accept energy from a nearby
singlet:
\begin{equation}
  S_{1,i}+T_{1,j}
  \longrightarrow S_{0,i}+T_{n,j}
  \longrightarrow S_{0,i}+T_{1,j}+\text{vibrational energy}.
  \label{eq:sta_process}
\end{equation}

A simulation would begin with one singlet excitation surrounded by neighboring triplet excitations, with all remaining sites left in their
electronic ground states. For a zero temperature simulation, every mode would occupy
the ground state of its molecule's electronic potential, while sampling from thermal
occupations would be needed for thermally occupied modes. The simulations could guide the discovery of emitters and packing
motifs that retain singlet populations under substantial triplet
density. If quenching is dominated by
near-resonant transfer into a particular higher triplet, the calculations
could test derivatives that shift that level or weaken the
corresponding vibronic coupling. Comparing alternative packing motifs
would test whether encounter-induced conversion can be suppressed
while retaining singlet transport. Singlet survival would provide a criterion for comparing candidates that meet independently established
emission requirements. Propagating several triplet excitons would
test whether a favorable ranking persists as excitation density and
spatial correlations change. Resolving which modes promote transfer
or subsequent relaxation would connect that ranking to specific
targets for molecular modification. 

\section{Discussion and Outlook}
In this work, we have presented a quantum algorithm for vibronic simulations of exciton-dynamics within molecular aggregates with connections to real-world technologically-relevant applications. Our resource estimates on representative system sizes, further showcase the efficiency of our algorithm. Namely, for a $6\times6$ aggregate system with four electronic states, and two vibrational modes per site, we estimate our algorithm to need $3.9 \times 10^3$ Toffoli gates to block encode the corresponding Hamiltonian using $573$ logical qubits.

\addvspace{\baselineskip}

A natural extension of the presented model Hamiltonian and algorithm is the inclusion of direction-dependent coupling, that is, for nearest neighbour couplings to differ in strength based on whether the neighbour is in the x- or y-direction within the lattice; capturing how directional differences in molecular stacking affect electronic coupling and its modulation by nuclear motion. Additionally, assigning local parameters by monomer species and distinct couplings to bonds within and across domains would enable simulations of exciton transfer at interfaces between different molecular species. Introducing vacancies, packing defects, and static variations in site energies and couplings would help determine which imperfections trap excitons and how they affect diffusion. Deriving these Hamiltonians from first-principles electronic structure calculations would connect the predicted dynamics to the composition and packing of candidate materials. Lastly, including interactions with an electronic bath~\cite{lang2026quantum} would further open a new range of technological applications.

\bibliography{bib}

\appendix
\section{Qubitization Subroutines}
\label{app:primitives}

\subsection{Multiplexed Position Operators}
\label{app:multiplexed_q}

The aggregate Hamiltonian contains real-space position operators $Q_{s,r}$ encoded in two's complement. If one can construct an efficient block-encoding of $Q_{s,r}$, then it is straightforward to build polynomials and bilinear terms such as $Q_{s,r}Q_{t,r'}$ via linear combinations of products of block-encodings. The resulting LCU normalizations combine via addition and multiplication in the same way the polynomial is computed, with each individual position operator being normalized by its operator norm \cite{pocrnic2026efficient, gilyen2019quantum, simon2025ladder}. For example, the terms $aQ_{s,r}+bQ_{s,r}Q_{t,r'}$ would have normalization $|a|\|Q\|+|b|\|Q\|^2$, where $\|Q\|=\Delta2^{k-1}$ for $k$ qubits to discretize the space in two's complement and grid spacing $\Delta=\sqrt{2\pi/2^k}$.

\addvspace{\baselineskip}

\begin{figure}[h!]
    \centering
    \includegraphics[width=0.7\linewidth]{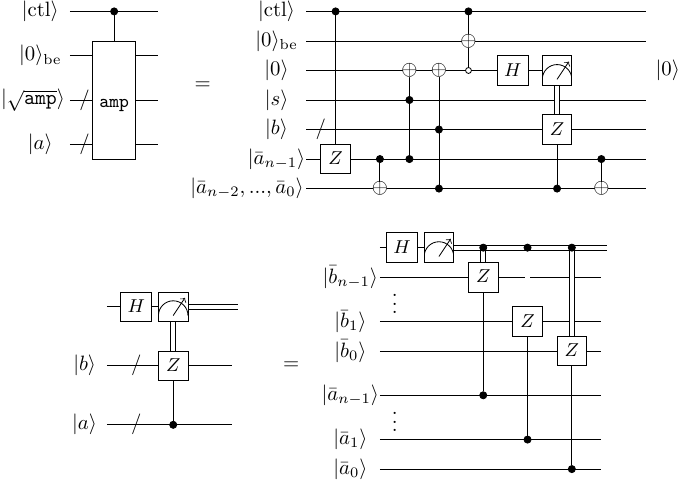}
    \caption{The $\mathtt{amp}$ routine from Ref.~\cite{pocrnic2026efficient} with improved uncompute that effectively halves the cost of the subroutine. Here $f$ and $c$ together represent the $\ket{\sqrt{\mathtt{amp}_k}}$ state, with the former labelling the sign contribution. The circuit also saves an additional Toffoli over the prior construction by eliminating a $\mathrm{CCC}Z$ in favour of a Toffoli that keeps the amplitude of the sign contribution when the integer is negative.}
    \label{fig:amp_uncompute}
\end{figure}

To construct our position operator block-encoding, we base our strategy on Lemma 8 of Ref.~\cite{pocrnic2026efficient}; however, we provide a factor of 2 improvement on the Toffoli count therein. At a high level, this construction uses a resource state $\ket{\sqrt{\mathtt{amp}}}$ which effectively encodes square roots of binary powers of one-hot encoded strings in superposition, as first proposed in Ref.~\cite{su2021fault}. The reason for the square root is that this appears as a part of PREP, and then amplitudes will be squared during $\text{PREP}^\dagger$. The range of the sum is up to $k-2$ to exclude the sign bit. The precise state we use is
\begin{equation}\label{eq:amp_state}
    \ket{\sqrt{\mathtt{amp}_k}}
    :=
    \frac{1}{2^{(k-1)/2}}
    \left(
        \ket{0}_c^{\otimes(k-1)}\ket{1}_f
        +
        \sum_{j=0}^{k-2}
        2^{j/2}X_j
        \ket{0}_c^{\otimes(k-1)}\ket{0}_f
    \right),
\end{equation}
which can be prepared by Figure 11 of Ref.~\cite{pocrnic2026efficient}. Then, using the SELECT circuit in Fig.~\ref{fig:amp_uncompute}, we can block encode the position operator $Q_{s,r}$, whose position value is stored in the register labelled by $\ket{x_{s,r}}$. The registers $c,f$ store $\ket{\sqrt{\mathtt{amp}_k}}$. Here the cost of PREP is $k-2$ Toffoli gates \cite{pocrnic2026efficient}, while the cost of SELECT is $k+1$.

It is often the case in our algorithms that we wish to build a multiplexed version of this operation, with signal block
\begin{align}
    \sum_{s=0}^{N_s-1}\sum_{r=0}^{M-1}
    \ket{s,r}\bra{s,r}\otimes\frac{Q_{s,r}}{\|Q\|}.
\end{align}
We further provide two circuit constructions with slightly different costs for the multiplexed $\mathtt{amp}$ routine. Writing $N_{\mathrm{pos}}=N_sM$, the first is to straightforwardly apply the circuit in Fig.~\ref{fig:amp_uncompute} to each $k$-qubit nuclear register, using a single $\ket{\sqrt{\mathtt{amp}_k}}$ state. In this case, the control bit for $\mathtt{amp}$ is just the bottom control in a unary iteration circuit, and each Toffoli ladder involves a different nuclear register, yet the same single resource state and block-encoding flag qubit. The non-Clifford cost of multiplexing $\mathtt{amp}$ in this way is $(N_{\mathrm{pos}}-1)+N_{\mathrm{pos}}(k+1)=N_{\mathrm{pos}}(k+2)-1$: the first term comes from unary iteration, and the second from copying $k$ bits for $N_{\mathrm{pos}}$ outcomes, along with an additional Toffoli per outcome to flip $\ket{0}_{\rm be}$. This still only uses a single additional clean ancilla qubit.

\addvspace{\baselineskip}

An alternative construction trades an additional $k$ clean ancillas to remove an additive factor of $N_{\mathrm{pos}}$ from the flag operation for each outcome. The idea is to initialize $k$ ancilla qubits that preemptively store the AND between the block-encoding flag bit and each of the $k$ bits of the $\ket{\sqrt{\mathtt{amp}_k}}$ state, given that these ANDs will need to be computed anyway. By initializing $\ket{-}_{\rm be}$ and then controlling $\mathrm{CC}Z$ gates on the unary outcome and these initialized ancillas, we can achieve the same outcome. The $\ket{-}$ state supplies a minus sign when the selected resource-state bit is $1$. If the corresponding system bit is also $1$, the $\mathrm{CC}Z$ cancels this sign. This is effectively the $Z$-basis equivalent of having the open control in Fig.~\ref{fig:amp_uncompute}. The cost of this operation is now $N_{\mathrm{pos}}(k+1)+k-1$ with $k$ clean ancillas. The parameters $N_{\mathrm{pos}},k$ and circuit width constraints determine which variant is favourable. All of the aforementioned costs assume access to a $\ket{\sqrt{\mathtt{amp}_k}}$ state.

\begin{figure}[h!]
    \centering
    \includegraphics[width=0.75\linewidth]{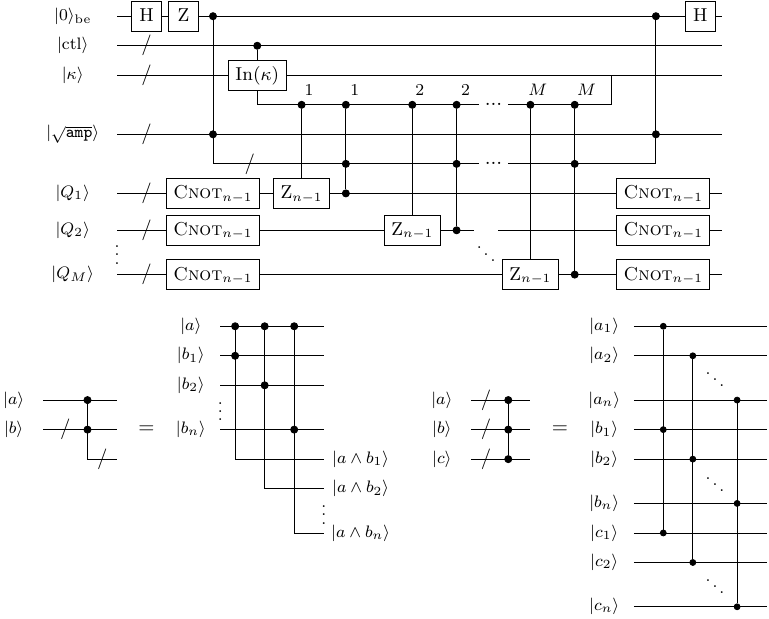}
    \caption{A multiplexed version of the $\mathtt{amp}$ routine. The $\textsc{Cnot}_{k-1}$ gate indicates a multi-target NOT gate controlled on bit $k-1$, the sign bit, for the first step of performing the additive inverse. This is the same \textsc{Cnot} ladder that appears in Fig.~\ref{fig:amp_uncompute}. The $\mathrm{In}(s,r)$ denotes unary iteration over the site and mode labels, with the outgoing wire representing the bottom control of the unary iteration circuit.}
    \label{fig:multiplex_amp}
\end{figure}

\subsection{Amplitude Data Loading}
\label{app:coeff}

% Keep the opening paragraph with the Amplitude Data Loading heading.
\begin{samepage}
Here we provide an efficient construction to block encode coefficients that are functions of quantum registers. For example, block-encoding the diagonal operator $\sum_j f(j)\ket{j}\bra{j}$, where $j$ need not be a single index. In our construction, these labels specify the mode, electronic shifts, and electronic inputs, and $f(j)$ is the corresponding normalized coefficient $\widetilde c_r^{(m_s,m_t,u,v)}$. At the circuit level, one can load $f(j)$ using QROM and then block encode it using a $\ket{\sqrt{\mathtt{amp}}}$ state via the circuit in Fig.~\ref{fig:amp_uncompute}, in an analogous way to how position operators are block-encoded. In this case, the bit-length $b$ of the $\ket{\sqrt{\mathtt{amp}_b}}$ state is chosen to approximate $f(j)$ to some precision, equal to the number of bits that would be loaded by QROM. However, rather than loading $f(j)$ in a register and using the procedure from App.~\ref{app:multiplexed_q}, we merge these operations into a more efficient subroutine that eliminates the separate QROM uncomputation.
\par
\end{samepage}
% Use a shorter paragraph gap here so the theorem fits on the page.
\medskip

\begin{figure}[h!]
    \centering
    \includegraphics[width=0.6\linewidth]{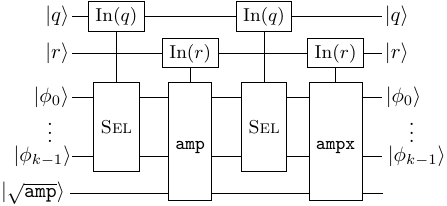}
    \caption{A two-stage version of amplitude loading, where the multiplexed $\mathtt{amp}$ operation uses either a unary-iteration-controlled version of Fig.~\ref{fig:amp_uncompute} or the multiplexed construction of Fig.~\ref{fig:multiplex_amp}.}
    \label{fig:sel_amp}
\end{figure}

When QROM is used to load binary data into a quantum register, it is necessary for it to be later uncomputed to free up the clean load register. While there exist techniques to perform this uncomputation at a cost significantly lower than that of the initial table lookup \cite{berry2019qubitization}, in the ideal case this additional cost is zero. To achieve this, we require a circuit whose signal block performs
\begin{equation}
    \label{eq:data_load_amp}
    \sum_{j=0}^{N-1}\psi_j\ket{j}
    \longmapsto
    \sum_{j=0}^{N-1}\psi_j f(j)\ket{j},
\end{equation}
without the intermediate step where $f(j)$ is stored in a clean quantum register. Our approach is to load the string into the $\mathtt{amp}$ routine directly by replacing the \textsc{Copy} operations in the QROM technique from Ref.~\cite{motlagh2026halving} with the $\mathtt{amp}$ routine. The data register in Fig.~\ref{fig:amp_uncompute} then stores dirty qubits XOR'd with the loaded data. An example circuit is displayed in Fig.~\ref{fig:sel_amp}, and a proof of correctness is given in Theorem~\ref{thm:amp_proof}. With this strategy, no data is explicitly loaded into clean ancillas, so there is no clean data register to uncompute.

\begin{theorem}
    \label{thm:amp_proof}
    Given a table of $N$ signed $b$-bit integers $a_j$, representing $f(j)=a_j/2^{b-1}$, and a batching parameter $B\in\{1,\ldots,N\}$, a circuit whose signal block performs Eq.~\ref{eq:data_load_amp} can be constructed using
    \begin{equation}
        2\left\lceil\frac{N}{B}\right\rceil
        +2B+2b(B+1/2)-4
    \end{equation}
    Toffoli gates, with
    \begin{equation}
        \max\left\{
            \left\lceil\log_2(N/B)\right\rceil,
            \left\lceil\log_2 B\right\rceil
        \right\}+b
    \end{equation}
    clean ancillas, or
    \begin{equation}
        2\left\lceil\frac{N}{B}\right\rceil
        +2B+2B(b+1)-4
    \end{equation}
    Toffoli gates, with
    \begin{equation}
        \max\left\{
            \left\lceil\log_2(N/B)\right\rceil,
            \left\lceil\log_2 B\right\rceil
        \right\}+1
    \end{equation}
    clean ancillas. Each implementation requires $Bb$ dirty ancillas to parallelize table lookup. The costs assume access to a $\ket{\sqrt{\mathtt{amp}_b}}$ state and that the table lookup is controlled.
\end{theorem}

\begin{proof}
This proof first explicitly works out the algebra of the $\mathtt{amp}$ operator, then shows how an equivalent construction can be obtained using dirty qubits and a modified circuit. Consider first the \textit{amp state}:
\begin{equation}
    \ket{\sqrt{\mathtt{amp}_b}}
    :=
    \frac{1}{2^{(b-1)/2}}
    \left(
        \ket{0}_c^{\otimes(b-1)}\ket{1}_f
        +
        \sum_{j=0}^{b-2}
        2^{j/2}X_j
        \ket{0}_c^{\otimes(b-1)}\ket{0}_f
    \right),
\end{equation}
where $f$ labels the sign contribution and $c$ is the bit-wise amplitude register. We first show the algebraic action of $\mathtt{amp}$ from Fig.~\ref{fig:amp_uncompute}, then show that a construction using dirty qubits achieves the same operation. Including the block-encoding qubit $\ket{0}_{\rm be}$ and the clean register containing $\ket{a}$, the bit string we wish to encode, the starting point of the standard $\mathtt{amp}$ routine is
\begin{equation}
    \frac{1}{2^{(b-1)/2}}
    \left(
        \ket{0}_c^{\otimes(b-1)}\ket{1}_f
        +
        \sum_{j=0}^{b-2}
        2^{j/2}X_j
        \ket{0}_c^{\otimes(b-1)}\ket{0}_f
    \right)
    \ket{0}_{\rm be}
    \ket{a_{b-1},a_{b-2},\ldots,a_0}.
\end{equation}
We suppress the normalization constant from here onward. Observe that the circuit in Fig.~\ref{fig:amp_uncompute}, assuming $\ket{\mathrm{ctl}}=\ket{1}$, performs
\begin{align}
    &(-1)^{a_{b-1}}
    \Biggl(
        \ket{0}_c^{\otimes(b-1)}\ket{1}_f
        X^{\lnot a_{b-1}}\ket{0}_{\rm be}
        \nonumber\\
    &\qquad+
        \sum_{j=0}^{b-2}
        2^{j/2}X_j
        \ket{0}_c^{\otimes(b-1)}\ket{0}_f
        X^{\lnot[c_j\land(a_{b-1}\oplus a_j)]}
        \ket{0}_{\rm be}
    \Biggr)
    \ket{a_{b-1},a_{b-2},\ldots,a_0}.
\end{align}
Here $X^{a_{b-1}}X=X^{\lnot a_{b-1}}$ flips the block-encoding qubit to $1$ when the sign bit is $0$, $c_j$ is the $j$th bit of the $c$ register, and $X^{\lnot[c_j\land(a_{b-1}\oplus a_j)]}$ comes from the second Toffoli in the circuit. The leading sign comes from the $Z$ applied to the sign bit. The XOR with $a_{b-1}$ comes from the \textsc{Cnot} controlled on the sign bit.

\addvspace{\baselineskip}

Now we show that the same operation can be achieved when $a$ is instead loaded with \textsc{Sel} into dirty qubits controlled on address $\ket{q}$, and $\mathtt{amp}$ is multiplexed on address $\ket{\eta}$, such that the global address is $j=qB+\eta$. For a computational-basis component of the dirty registers, write their state as $\bigotimes_{l=0}^{B-1}\ket{\phi_l}$, where each $\phi_l$ is a $b$-bit string. Starting with \textsc{Sel}, we have
\begin{align}
    &\ket{q}\ket{\eta}
    \left(
        \ket{0}_c^{\otimes(b-1)}\ket{1}_f
        +
        \sum_{j=0}^{b-2}
        2^{j/2}X_j
        \ket{0}_c^{\otimes(b-1)}\ket{0}_f
    \right)
    \ket{0}_{\rm be}
    \bigotimes_{l=0}^{B-1}\ket{\phi_l}
    \nonumber\\
    &\xrightarrow{\textsc{Sel}}
    \ket{q}\ket{\eta}
    \left(
        \ket{0}_c^{\otimes(b-1)}\ket{1}_f
        +
        \sum_{j=0}^{b-2}
        2^{j/2}X_j
        \ket{0}_c^{\otimes(b-1)}\ket{0}_f
    \right)
    \ket{0}_{\rm be}
    \bigotimes_{l=0}^{B-1}
    \ket{\phi_l\oplus a_{qB+l}}.
\end{align}
To simplify notation, since $\mathtt{amp}$ acts only on the register storing $\ket{\phi_\eta\oplus a_{qB+\eta}}$, we use $a_j$ for the $j$th bit of $a_{qB+\eta}$ and $\phi_j$ for the corresponding dirty bit. With this notation,
\begin{align}
    \xrightarrow{\mathtt{amp}}\quad
    &\ket{q}\ket{\eta}
    (-1)^{\phi_{b-1}\oplus a_{b-1}}
    \Biggl(
        \ket{0}_c^{\otimes(b-1)}\ket{1}_f
        X^{\lnot(\phi_{b-1}\oplus a_{b-1})}
        \ket{0}_{\rm be}
        \nonumber\\
    &\quad+
        \sum_{j=0}^{b-2}
        2^{j/2}X_j
        \ket{0}_c^{\otimes(b-1)}\ket{0}_f
        X^{\lnot[
            c_j\land(
                (\phi_{b-1}\oplus a_{b-1})
                \oplus(\phi_j\oplus a_j)
            )
        ]}
        \ket{0}_{\rm be}
    \Biggr)
    \bigotimes_{l=0}^{B-1}
    \ket{\phi_l\oplus a_{qB+l}}
    \nonumber\\
    \xrightarrow{\textsc{Sel}}\quad
    &\ket{q}\ket{\eta}
    (-1)^{\phi_{b-1}\oplus a_{b-1}}
    \Biggl(
        \ket{0}_c^{\otimes(b-1)}\ket{1}_f
        X^{\lnot(\phi_{b-1}\oplus a_{b-1})}
        \ket{0}_{\rm be}
        \nonumber\\
    &\quad+
        \sum_{j=0}^{b-2}
        2^{j/2}X_j
        \ket{0}_c^{\otimes(b-1)}\ket{0}_f
        X^{\lnot[
            c_j\land(
                (\phi_{b-1}\oplus a_{b-1})
                \oplus(\phi_j\oplus a_j)
            )
        ]}
        \ket{0}_{\rm be}
    \Biggr)
    \bigotimes_{l=0}^{B-1}\ket{\phi_l}
    \nonumber\\
    \xrightarrow{\mathtt{ampx}}\quad
    &\ket{q}\ket{\eta}
    (-1)^{\phi_{b-1}}
    (-1)^{\phi_{b-1}\oplus a_{b-1}}
    \Biggl(
        \ket{0}_c^{\otimes(b-1)}\ket{1}_f
        X^{\phi_{b-1}}
        X^{\lnot(\phi_{b-1}\oplus a_{b-1})}
        \ket{0}_{\rm be}
        \nonumber\\
    &\quad+
        \sum_{j=0}^{b-2}
        2^{j/2}X_j
        \ket{0}_c^{\otimes(b-1)}\ket{0}_f
        X^{c_j\land(\phi_{b-1}\oplus\phi_j)}
        X^{\lnot[
            c_j\land(
                (\phi_{b-1}\oplus a_{b-1})
                \oplus(\phi_j\oplus a_j)
            )
        ]}
        \ket{0}_{\rm be}
    \Biggr)
    \bigotimes_{l=0}^{B-1}\ket{\phi_l}
    \nonumber\\
    =\quad
    &\ket{q}\ket{\eta}
    (-1)^{a_{b-1}}
    \Biggl(
        \ket{0}_c^{\otimes(b-1)}\ket{1}_f
        X^{\lnot a_{b-1}}\ket{0}_{\rm be}
        \nonumber\\
    &\quad+
        \sum_{j=0}^{b-2}
        2^{j/2}X_j
        \ket{0}_c^{\otimes(b-1)}\ket{0}_f
        X^{c_j\land(\phi_{b-1}\oplus\phi_j)}
        X^{\lnot[
            c_j\land(
                (\phi_{b-1}\oplus a_{b-1})
                \oplus(\phi_j\oplus a_j)
            )
        ]}
        \ket{0}_{\rm be}
    \Biggr)
    \bigotimes_{l=0}^{B-1}\ket{\phi_l}.
\end{align}
In the last step, we apply $\mathtt{ampx}$, which is the same circuit as Fig.~\ref{fig:amp_uncompute} with the open control of the final Toffoli acting on $\ket{0}_{\rm be}$ changed to a closed control. The added $\mathtt{x}$ indicates a Pauli conjugation of the control. The sequence produces the correct phase and the desired $X^{\lnot a_{b-1}}$ in the $\ket{1}_f$ branch. It remains to resolve the action in the $\ket{0}_f$ branch:
\begin{align}
    &X^{c_j\land(\phi_{b-1}\oplus\phi_j)}
    X^{\lnot[
        c_j\land(
            (\phi_{b-1}\oplus a_{b-1})
            \oplus(\phi_j\oplus a_j)
        )
    ]}
    \nonumber\\
    &\quad=
    X^{c_j\phi_{b-1}\oplus c_j\phi_j}
    X^{1\oplus(
        c_j\phi_{b-1}
        \oplus c_ja_{b-1}
        \oplus c_j\phi_j
        \oplus c_ja_j
    )}
    \nonumber\\
    &\quad=
    X^{1\oplus
        c_j\phi_{b-1}
        \oplus c_j\phi_j
        \oplus c_j\phi_{b-1}
        \oplus c_ja_{b-1}
        \oplus c_j\phi_j
        \oplus c_ja_j
    }
    \nonumber\\
    &\quad=
    X^{1\oplus c_ja_{b-1}\oplus c_ja_j}
    \nonumber\\
    &\quad=
    X^{\lnot[c_j\land(a_{b-1}\oplus a_j)]}.
\end{align}
This matches the operation we set out to enact, completing this part of the proof. The final action is independent of the dirty strings $\phi_l$, and all dirty registers are restored. By linearity, the same result holds for arbitrary dirty states, including those entangled with other registers.

\addvspace{\baselineskip}

In terms of the Toffoli cost, \textsc{Sel} costs $\lceil N/B\rceil-1$, and multiplexed $\mathtt{amp}$ costs either $B(b+2)-1$ using one clean ancilla, or $B(b+1)+b-1$ using $b$ clean ancillas, depending on whether the construction of Fig.~\ref{fig:amp_uncompute} or Fig.~\ref{fig:multiplex_amp} is used. In the latter case, the $b$ ANDs between the block-encoding flag and the resource-state bits need only be computed once, so this cost does not double for two applications of $\mathtt{amp}$. Combining these costs gives the claimed result.
\end{proof}

% Leave room for both appendix headings and the opening paragraph.
\Needspace{11\baselineskip}
\section{Algorithm Extensions}

\subsection{Qubitization with $d$ Degrees of Coupling}
\label{subsec:degrees}

In \cref{subsec:int}, each linear term uses a single endpoint bit $p$ and mode index $r$ to apply one position operator. To extend this to degree $d$, $\Prep$ instead prepares $d$ endpoint-mode pairs $(p_1, r_1), \dots, (p_d, r_d)$, where each $p_j \in \{0,1\}$ selects site $s$ or $t$ and each $r_j \in \{0,\dots,M\}$ selects a mode, with $r_j = M$ denoting the identity. For a monomial $\mathbf Q_s^\alpha \mathbf Q_t^\beta$ of degree $|\alpha|+|\beta| \leq d$, we assign $\alpha_r$ pairs to $(0, r)$ and $\beta_r$ pairs to $(1, r)$ in non-decreasing order, and pad the remaining $d - |\alpha| - |\beta|$ slots with $(0, M)$. On-site terms set all $p_j = 0$ and $\beta = \mathbf{0}$.

\addvspace{\baselineskip}

In $\Select$, we apply the multiplexed position routine (\cref{app:multiplexed_q}) sequentially for $j = 1, \dots, d$, using a separate $\mathtt{amp}$ state and flag ancilla register for each factor (\cref{sec:lcu_and_products_of_BE}). For each iteration $j$, we add $p_j$ to the coordinate register along direction $\mu$, apply the position block-encoding for $r_j < M$, and subtract $p_j$ to restore the initial coordinate before proceeding to $j+1$. Projecting the $d$ flag registers onto $\ket{0}^{\otimes d}$ gives
\begin{align}
    \prod_{j=1}^d \frac{Q_{s_{p_j}, r_j}}{\|Q\|}
    =
    \frac{\mathbf Q_s^\alpha \mathbf Q_t^\beta}
    {\|Q\|^{|\alpha|+|\beta|}}.
\end{align}

The coefficient lookup (\cref{app:coeff}) takes the $d$ endpoint-mode pairs alongside $(m_s, m_t, u, v)$ to block-encode $D_{\alpha,\beta,m_s,m_t}^{(0,1)} / \|D_{\alpha,\beta,m_s,m_t}^{(0,1)}\|$, while $\Prep$ weights each term by $\|Q\|^{|\alpha|+|\beta|}\|D_{\alpha,\beta,m_s,m_t}^{(s,t)}\|$ (times $N_s$ for on-site terms or $N_{\mathrm{NN}}$ for nearest-neighbour terms). Electronic register routing and the XOR shifts $\boldsymbol{X}_{m_s,m_t}^{(s,t)}$ remain unchanged.

\subsection{Qubitization in Three Dimensions}
\label{subsec:3d}

For a three-dimensional $N_x \times N_y \times N_z$ lattice, there are $N_s = N_xN_yN_z$ sites indexed by $s=(s_x,s_y,s_z)$. The harmonic and on-site terms use the same construction as in two dimensions, with the uniform coordinate preparation extended to all three registers.

\addvspace{\baselineskip}

For nearest-neighbour terms, we expand $\mu$ to two qubits to select the positive $x$, $y$, or $z$ direction ($\mu \in \{0,1,2\}$). In $\Prep$, $\ket{\mu}$ is prepared with amplitudes weighted by the number of valid bonds along each axis, and the site registers are prepared uniformly over $s_x \in \{0,\ldots,N_x-1 - (\mu =0)\}$, $s_y \in \{0,\ldots,N_y-1 - (\mu = 1)\}$, and $s_z \in \{0,\ldots,N_z-1 - (\mu = 2)\}$, counting each of the $N_{\mathrm{NN}}$ neighbouring pairs once. Controlled on $\mu$, we add $p$ to the selected coordinate register to form $s_p$, apply the position block-encoding, swap the corresponding electronic registers, and perform the remaining operations as in the two-dimensional algorithm.

\end{document}